\documentclass[11pt,a4paper]{scrartcl}
\usepackage{moreverb,xurl}
\usepackage{csquotes}
\usepackage[english]{babel}
\usepackage[colorlinks,bookmarksopen,bookmarksnumbered,citecolor=blue,urlcolor=blue,linkcolor=blue]{hyperref}
\usepackage{graphicx}
\usepackage{booktabs}
\usepackage{amsmath}
\usepackage{subfigure}
\usepackage{todonotes}
\usepackage[style=apa,
			citestyle=authoryear,
			sorting=nyt,
			sortcites=true,
			autopunct=true,
			hyperref=true,
			abbreviate=false,
			backref=false,
			dashed=false,
			maxcitenames=2, 
		    apamaxprtauth=999, 
			uniquename=false,
			uniquelist=false,
			backend=biber]{biblatex}

\DeclareFieldFormat{titleaddon}{\mkbibbrackets{#1}}

\renewbibmacro*{title}{%
  \printfield[titlecase]{title}%
  \iffieldundef{titleaddon}
    {}
    {%
      \setunit{\addspace}%
      \printfield{titleaddon}%
    }%
  \newunit
}

\begin{document}

\title{Methodological Issues of the German 2022 Census}
\author{
    Rainer Schnell\\
    \small University of Duisburg-Essen, Germany
    \and
    Rainer Lenz\\
    \small TH Köln University of Applied Sciences, Germany
}

\maketitle

\begin{abstract}
In June 2024, the German Federal Statistical Office released the official results of the 2022 Population and Housing Census.  This paper summarises and updates an independent comprehensive technical report that systematically assesses the census's principal methodological components. The evaluation focuses on critical aspects of the census design and implementation, identifying several substantive concerns that may affect final estimates. Key issues examined include an unusual definition of the target population, determination of sample size, estimation of the projection model and its standard error, the neglect of nonsampling errors, the restricted availability of detailed methodological documentation and the methodological choice of using a follow-up survey instead of a post-enumeration survey (PES) for coverage evaluation. The results could inform methodological discussions of future register census implementations which   require additional surveys.

\end{abstract}

\textbf{Keywords}\normalfont \, Census, Undercount,  Nonsampling Errors, Sampling Errors, PES
\section{Introduction}

Population censuses support public administration, policymaking, and resource allocation by providing trustworthy data on population size, geographical distribution, age structure, and socioeconomic characteristics. In Germany, the census is produced by a decentralised network consisting of the Federal Statistical Office (Destatis) and the statistical offices of the sixteen federal states. Operating under a unified legislative framework, the federal statistical offices are responsible for data collection, while Destatis is responsible for methodological issues, coordination, and federal-level dissemination \parencite{Destatis2026b}.

Because of the COVID-19 pandemic the 2021 Census was postponed to 15 May 2022. The population counts were released on 25 June 2024 \parencite{Brand2024}. Throughout 2024, public debate intensified over the results, the methodology, and their implications for municipalities. More than 500 municipalities pursued legal challenges to the census results after the rejection of their initial objections. A subset of 302 municipalities commissioned the authors to evaluate the census methodology. The report was completed in December 2025  \parencite{SchnellLenzSchmidt2026}. This paper summarises and updates the findings of this 100-page technical report.

\section{A brief description of the census design}

To implement the EU-wide 2021/2022 census round, Germany opted for a register-based method and supplemented existing population registers with complementary and corrective measures. The German 2022 Census metho\-do\-lo\-gy was very similar to the 2011 one.

 The model in both censuses was neither a register-census nor a traditional census. It was a register-based census, corrected by small-area estimates using a 10\,\% household sample in 6\,499 PSUs. In addition to the population register, a random sample-based household survey and a full enumeration at addresses with residential homes and shared accommodation were implemented. Both enumerations aimed to compare the number of people who live at an address with the population register as of the census reference date. These results were projected to the municipality's total population \parencite{Dittrich2022English}. We discuss each major step of the 2022 Census in the following sections.

\section{Definition of population}\label{sec:Population}

The Conference of European Statisticians \parencite{UNECE2015} recommended for the census to define the usually resident population as those
persons who have their place of usual residence in the country at the census reference time and have lived, or intend to live, there for a continuous period of time of at least 12 months (R393). The place of usual residence is defined in R392 as the geographic place where the enumerated person usually spends their daily rest assessed over a defined period of time including the census reference time.

Of the 45 countries reporting their population definition in the UNECE survey \parencite[66]{UNECE2026}, a majority of 31 used the recommended definition. 10 others used what is called \enquote{registered population}. Of these 10, two countries used specific definitions of registered population \parencite[96]{UNECE2026}. As one of these, Germany used a definition where the place of residence is the place where the person should be registered, if the person is acting according to law. Therefore, this can be decided only by considering the details of the personal living conditions, for example, the number of residences and specific rules given by the German registration law.

Since this is impossible in a register-based census, the results of an additional 10\% household survey are used to estimate the population count. However, the survey did not ask detailed questions about living conditions.\footnote{The census questionnaire is not available on the web. You must request a copy from Destatis by email. The questionnaire (question 9) asks for the address of the primary residence on census day. The rules for determining the place of residence from the census information are not published.} The purpose of the household survey was twofold: to collect information on quasi-identifiers, such as name and date of birth, for comparison with the registers, and to collect information on secondary census characteristics, such as marital status, education, and labour force participation. Proxy responses were allowed. 

Regarding homelessness, \textcite[para. 780]{UNECE2026} distinguished between primary homeless (people living in the streets without a shelter) and secondary homeless (persons with no place of usual residence who live in shelters, institutions for the homeless or other living quarters). Germany didn't follow the concept of primary homelessness. Moreover, people are counted as secondary homeless only when they are registered in a shelter home \parencite[153]{UNECE2026}. 

Therefore, the census does not cover migrants, asylum seekers, and homeless people, who are not recorded in either the population register or the additional household survey. \textcite{Vorndran2024} notes that a review of the census's methodological design found that no methodological adjustments to existing approaches are required to enumerate asylum-seekers from Ukraine. No explanation is provided for this assertion: neither the nature of the review nor a source is specified.

\section{Sample Size for the Household Survey}\label{sec:SampleSize}
\label{sec:Sampling}

Beyond Destatis's obligation to comply with EU regulations on decennial censuses \parencite{EU2008Census}, the main use of the census in Germany is to determine the population count for fiscal transfers to municipalities. Depending on the size of the municipality, the census law fixed the required precision (see Section \ref{sec:MissingPrecision}). Since Germany had about 10\,786 municipalities of widely varying size, for sampling purposes, smaller communities are grouped into units (\enquote{sampling points}, SMP). Furthermore, large urban centres are split into multiple SMPs. In total, 6\,499 SMPs were used.

For each SMP, the household survey sample was stratified according to the expected number of people at an address, based on the register. The number of strata and the stratum limits were adopted for each municipality. Up to 16 strata were used. The sampling fraction $f$ for the lower strata was fixed, but the two largest strata received larger sampling fractions. In addition, separate strata were used for residential homes ($f=1$), collective accommodations ($f=1$), and addresses with zero registered people at the time of sampling ($f=0.2$), which should have registered after sampling but before the census reference day.

As in the 2011 Census, the sample size for each SMP is calculated by a general linear regression model (\cite{Burgard2020}). The core idea of the modelling consists of a Horvitz-Thompson estimator of the sample result supplemented by a linear regression model. Destatis denotes this estimator as GREG (for Generalised Regression). This GREG estimator uses auxiliary information on people registered at an address.\footnote{In the publications, Destatis refers to two different models by the same name (GREG): one estimator is used to determine sample size, and a different GREG model is used to project the sample to a population estimate (see Section \ref{sec:Projection}). It should be noted that these two models were considered independently in the census.} 

Within the register data, the deviations between the projection of the sample and the register are used to correct the free projection. In the literature, such estimators are usually referred to as combined estimators \parencites[165]{Cochran1977}[117]{Hankin2019}. Since the estimator is used at this stage for sampling ahead of the 2022 Census, Destatis had to use data from the 2011 Census sample. 

Let $Y$ be the observed number of people at the addresses, and let the auxiliary variable $X$ denote the registered number of people at these addresses in the population register. It is important to note that the sampling units are not people, but inhabited addresses. We denote a specific address by $k$ and its population count by $x_k$ (population register) and $y_k$ (2011 Census sample). Hence, the pairs $(x_{k}, y_k)$ are available for the old sample. The resulting correlation is used to estimate the 2022 sample size. The stronger the correlation between $X$ and $Y$, the more the total value estimate for $Y$ (denoted as $\hat{\tau}_Y$) will converge toward that of $X$ (denoted as $\hat{\tau}_X$). If the total value obtained by projecting the sample values is over- or underestimated by $\hat{\tau}_X$, this should tend to apply to $\hat{\tau}_Y$ as well. Therefore, the success of the projection rests on the assumption that a strong relationship exists between the number of people observed at an address in the population registers and the corresponding count in the 2022 Census sample.\\
The equation for the combined total value estimator $\hat{\tau}_Y$  is \parencite{BurgardMuennichRupp2019}
\begin{equation}
\hat{\tau}_{kR} = \sum_{h=1}^{H} N_{h} \cdot (\bar{y}_{h} + (\bar{X}_{h} - \bar{x}_{h}) \cdot \beta). \label{eq:combined}
\end{equation} 
Note that in the 2022 Census, the number of people registered at address $k$ is also used as stratification variable, giving $h = 1, \ldots, H$ strata. The first sum, $\sum_{h=1}^{H} N_{h} \cdot \bar{y}_{h}$, is the unadjusted free projection, while the remaining sum includes the correction outlined above. 

Since the sample is stra\-ti\-fied and not an SRS, the coefficient  $\beta$ is not determined via OLS, but rather by minimising the variance $var(\hat{\tau})$. This gives

\begin{equation} 
\beta_{kR,min} = \frac{\sum_{h=1}^{H} \gamma_{h}^{2} \,\frac{1-f_{h}}{n_{h}} \,S_{yxh}}{\sum_{h=1}^{H} \gamma_{h}^{2} \,\frac{1-f_{h}}{n_{h}} \,S_{xh}^{2}} \,, 
\end{equation} 

\noindent where $\gamma_{h}=\frac{N_{h}}{N}$ and $f_{h}=\frac{n_{h}}{N_{h}}$. The variance of the total value estimator is then given by

\begin{equation} 
\label{eq:varianz-stichprobe}
V(\hat{\tau}_{kR}) = \sum_{h=1}^{H} N_{h}^{2} \cdot \frac{1-f_{h}}{n_{h}} \cdot (S_{yh}^{2} - 2 \beta S_{xyh} + \beta^{2} S_{xh}^{2}) \,. 
\end{equation} 

\noindent Here, $S_{yh}^{2}$ and $S_{xh}^{2}$ denote the variances of $X$ and $Y$ in stratum $h$, and $S_{xyh}$ denotes the corresponding covariance.

Using the relationship between the auxiliary variable and the target variable to estimate the required sample size rests on two implicit assumptions: the correlation has to be large and should not vary between strata.  

A problem with a smaller-than-expected correlation was already noted by \textcite{Bihler2013} for the 2011 Census. The squared correlation used in the design of the 2011 Census was $0.986$, but the observed mean squared correlation was $0.841$. Furthermore, using an example municipality \textcite{Bihler2013} showed large variations in the squared correlations between strata ($0.550 - 0.943$). For the 2022 Census, no such correlations have been published.

Destatis's approach assumes a constant regression coefficient $\beta$ (see Equation \ref{eq:combined}) across all strata, which corresponds to a combined estimation. In contrast to this, the textbook \parencite[197]{KrugNourneySchmidt2001} repeatedly cited in the Destatis publication on the design of the 2011 Census \parencite{Muennich2012} points out that combined regression estimation is appropriate only when the regression coefficients of the strata do not exhibit substantial differences. If this condition is not met, \textcite[198]{KrugNourneySchmidt2001} explicitly recommend either conducting separate regression estimations for each group or employing a model that allows for stratum-specific coefficients. In the design of the census sample \parencite{Klink2022}, the sampling fraction varied by stratum, as mentioned above. However, an algorithm for implementing a reproducible allocation has not been published. 

Furthermore, it is recommended that the stratification variable not be used simultaneously as an independent variable in the regression model \parencite[197]{KrugNourneySchmidt2001}. However, as noted above, in the 2022 Census sampling design, the number of people registered at address $k$ serves as both the independent variable and the stratification variable \parencite[25]{BurgardMuennichRupp2019}. 

It should be mentioned that the sample size was increased by 40\% \parencite{Klink2022} due to recommendations based on simulations to ensure nominal coverage probabilities of 95\% \parencite{Burgard2020}. As detailed in Section \ref{sec:MissingPrecision}, the precision target was missed by more than a factor of 2 in 21.7\% of municipalities. Regarding the precision of the estimates, the simulation results do not agree with the reported census results. The use of combined estimation and the double use of the number of registered people at an address might be among the causes of this result.

\section{Linear Model of Projection}\label{sec:Projection}

For the projection of the household sample to the population estimates, the 2022 Census employed a model very similar to the approach adopted for the 2011 Census. The model incorporated eleven auxiliary variables: the total number of people registered at each address, the number of registered males, the number of registered German citizens, and the number of registered people in each of eight age categories.

Given the nature of these auxiliary variables, the potential for multicollinearity (see Section \ref{sec:Multikoll}) seem to deserve particular attention. However, to the best of the author's knowledge, Destatis census publications do not discuss the potential implications of multicollinearity. Similarly, no discussion appears to address an analysis of the prediction model's residuals.

Unlike the model for determining sample sizes (see Section \ref{sec:Sampling}), a coefficient vector $\beta = (\beta_{1}, \ldots, \beta_{11})$ is estimated. The equation for the total value estimation of the population size $t$ used is \parencite[25]{LorentzZwick2025Anschriftenstichprobe}:
\begin{equation}
\hat{t}_{y, d, G R E G}=\sum_{k \in s_d} d_k y_k+\sum_{j=1}^J \hat{\beta}_j\left(\sum_{k \in U_d} \mathbf{x}_{k j}-\sum_{k \in s_d} d_k \mathbf{x}_{k j}\right),
\label{eq:t-dach}
\end{equation}

where $J = 11$ and $\hat{\beta}_j$ denotes the $j$-th component of the vector $\hat{\beta}$ of the estimated regression coefficients. The first sum on the right-hand side of Equation \ref{eq:t-dach} describes the unconstrained projection weighted by the reciprocal inclusion probabilities $d_k$. The second sum is the correction using the population register, in which the sample elements are weighted by $d_k$. 

The design weights were calculated after deleting sampling units with nonresponse \parencite{HSL2025}. If nonresponse occurred systematically (for example, people in some large buildings differ in their registration behaviour or level of cooperation from those in other buildings in the same stratum), these nonresponses will affect the estimate.
 
The coefficient vector ${\beta}$ must be estimated beforehand from the multiple regression of $Y$ on $X$, in which the $x_k$ are weighted according to their stratum membership. This is the classical weighted OLS estimator
\begin{equation}
\hat{\beta}=\left(\sum_{k \in s_d} d_k \mathbf{X}_k \mathbf{X}_k^T\right)^{-1} \sum_{k \in s_d} d_k \mathbf{X}_k y_k \, .
\label{eq:beta-dach}
\end{equation}

This estimator is the best linear unbiased estimator if certain assumptions hold. Foremost, the error terms have to be identically and independently distributed. The main problem here may be interviewer effects \parencite{WestBlom2017}, which can affect nonresponse and the measurement of dependent and independent variables (see Section \ref{sec:InterviewerEffects}). None of the issues in this section is discussed by Destatis.

\section{Concepts applied for reporting precision}\label{sec:Precision} 

The 2022 Census Act stipulates different precision requirements for different sizes of municipalities (see Section \ref{sec:MissingPrecision}). These precision requirements of the 2022 Census Act are formulated as targets rather than as binding accuracy thresholds. The act specifies that the respective levels of accuracy are to be \emph{aimed for}. Thus, the act acknowledges that the precision targets may not be achieved in all SMPs. However, failure to attain the targeted level of precision does not trigger anything: additional fieldwork is excluded by law. The precision targets are therefore design objectives, not quality thresholds.
 
Since the targeted precision must be fixed ex-ante for the census, the estimated standard error will differ ex-post. The Census Act does not prescribe the equations for computing these standard errors. For example, details such as the effects of stratification, clustering or interviewer effects have to be considered, but they are not regulated in the Act. 

In the statistical results given to the municipalities, Destatis used the concept of an \emph{actually realised relative standard error} for the ex-ante standard errors. This term is not used in technical literature on survey sampling.

\subsection{The reported standard error}
\label{sec:rse}

Although the targeted precision is specified in the 2022 Census Act, the definition of the ex-post precision measure reported by Destatis has not been documented in any published source. Following several weeks of repeated enquiries to Destatis’s information service, it became clear that this estimate is based on a residual variance estimator associated with the projection model discussed in Section \ref{sec:Projection}. \textcite{LorentzZwick2025Anschriftenstichprobe} cite this estimator as $\hat{V}\left(\hat{t}_{y, d, \textrm{GREG}}\right)$, but no mathematical derivation or reference is given. By using this residual variance, \textcite{LorentzZwick2025Anschriftenstichprobe} compute the model-based relative standard error for the estimated population as 
\begin{equation}
\operatorname{rse}\left(\hat{t}\right):=\frac{\sqrt{\widehat{V}\left(\hat{t}\right)}}{\hat{t}} \,.
\label{eq:tatsRSE}
\end{equation}

\textcite{LorentzZwick2025Anschriftenstichprobe} do not provide any derivation or specific reference for their formula. In general, the variance of the total value estimator can be estimated as 
\begin{equation}
\hat{V}\left(\hat{t}_{y, d}\right) = \frac{N_{d}^2}{n_{d}} (1 - \frac{n_{d}}{N_{d}}) \cdot {S}_{Y \rightarrow X}^2 \,, 
\label{eq:residual89}
\end{equation}
where $n_d$ and $N_d$ denote the number of observations in the sample and in the population of all observations in the SMP $d$, respectively. Of particular interest is the nature of the quantity ${S}_{Y \rightarrow X}^2$, that is, the error variance observed in the regression of $Y$ on $X$, describing the degree to which the residuals of a regression deviate from their mean.

Note that ${S}_{Y \rightarrow X}^2$ is from a multiple regression, where the explanatory variable $X$ is replaced by a vector of variables $X_i, i = 1, \ldots, J$, with $J = 11$. By adding suitable explanatory variables $X_i$, the residuals are reduced. Since $J$ coefficients $\beta_i, i = 1, \ldots, J$ must be estimated, the model degrees of freedom are also reduced. Therefore, the residual variance can be estimated by 

\begin{equation}
{S}_{Y \rightarrow X}^2 := \frac{1}{n_{d}-J-1} \cdot \sum_{k \in s_{d}}(v_{k}-\bar{v}_{d})^2 \, ,
\label{eq:ResiduenVarianz}
\end{equation}

where $v_k$ denotes the weighted residuals observed in the sample at address $k$ and $\bar{v}_{d}$ denotes their arithmetic mean.

\textcite{LorentzZwick2025Anschriftenstichprobe} do not consider the reduction in degrees of freedom in the variance estimation. Therefore, the variance is slightly underestimated for most SMPs. For small SMPs, this effect can be considerable. More important is the fact that the variance estimate uses a stratification by the number of registered people at the addresses:

\begin{equation}
\hat{V}\left(\hat{t}\right) = \sum_{h=1}^H \frac{N_{d,h}^2}{n_{d,h}}\left(1-\frac{n_{d,h}}{N_{d,h}}\right) \frac{1}{n_{d,h}-1} \sum_{k \in s_{d, h}}\left(v_k-\bar{v}_{d, h}\right)^2 \,.
\label{eq:residualvarianzLZ}
\end{equation}

The estimator is essentially a weighted sum of the stratum-specific variance estimates. However, the estimator for the parameter of interest here (the number of people at an address $k$) is not stratified. Therefore, it is surprising that a stratified variance estimator is used for the unstratified estimator of the total given in Equation \ref{eq:t-dach}. \textcite{LorentzZwick2025Anschriftenstichprobe} do not explain why the regression model is fitted across all strata while the variance is estimated separately within each stratum.\footnote{We repeatedly contacted Destatis's information service to clarify how the standard error is estimated. In response, \textcite{Deville1992} and \textcite{Saerndal1992} were provided as global references. These texts give no explicit derivation for this equation.}

The use of stratification for variance estimation of an unstratified model is likely to result in a substantial reduction in the estimated variance. Consequently, the estimator's precision is overstated, leading to an overly optimistic assessment of its actual precision. Since the required data is not available outside Destatis, this effect cannot be quantified for the whole population. It will be discussed in a case study in Section \ref{sec:Hanau}.

\subsection{Targeted and reported precision}\label{sec:MissingPrecision}

For municipalities with more than 10\,000 people, the 2022 Census Act prescribed a maximum relative standard error of 0.5\,\%. For smaller municipalities with at least 1\,000 residents, a smooth transition was sought, using a precision-targeting function, toward an absolute standard error of 15 people for municipalities with 1\,000 residents. In general, a precision-targeting function could be anything, and Destatis has chosen a specific function \parencite{Burgard2020}. In the discussions of the 2022 Census, this function has received most attention \parencite{Bleninger2020}. When the chosen function is compared with a linear function over the interval, the maximum absolute difference in the resulting sample size is 4 observations. Therefore, this choice of function has a very minor effect on census results and will not be discussed in detail.

The Quality Report for the 2022 Census \parencite[11]{DestatisZensus2022QB2024}, published in October 2024, reports only one measure of precision, namely a mean relative standard error for population figures of 0.96\,\% across all municipalities.\footnote{In an Excel-Sheet on its homepage  \textcite{Destatis2024Excel} gives for the total population of Germany an estimated standard error of $0.02\,\%$, resulting in a reported 95\,\% confidence interval of 82\,684\,792 to 82\,737\,772 people.} Further details were given a month later in a publication by \textcite{LorentzZwick2025Anschriftenstichprobe}. They tabulate the ex-ante relative standard errors (see Table \ref{tab:LorentzTable2}). 

\begin{table}[htbp]
    \centering
    \begin{tabular}[t]{@{}lrrrrrr@{}}
    \toprule
   \multicolumn{1}{c}{Municipality} 
    & \multicolumn{2}{c}{Target}
    & \multicolumn{2}{c}{Target missed}\\
   \multicolumn{1}{c}{size} & \multicolumn{2}{c}{missed}   & \multicolumn{2}{c}{by $ > \textrm{factor 2}$}
    
    & \multicolumn{2}{c}{Total} \\
     \cmidrule(lr){1-1} \cmidrule(lr){2-3} \cmidrule(lr){4-5} \cmidrule(lr){6-7}
    \multicolumn{1}{c}{inhabitants}&n&\%&n&\%&n\\
    \midrule
    $< 10\,000$ & 3\,330 & 71.5 & 980 & 21.1 & 4\,655 & \\
    $10\,000 - 50\,000$ & 1511 & 94.1 & 428 & 26.7 & 1\,606 & \\
    $50\,000 - 100\,000$ & 81 & 72.3 & 3 & 2.7 & 112 & \\
    $> 100\,000$ & 30 & 23.8 & 0 & 0.0 & 126 & \\
    \midrule
    Total & 4\,952 & 76.2 & 1\,411 & 21.7 & 6\,499 & \\
    \bottomrule
    \end{tabular}
    \caption{Reported missed precision targets by municipality size. The table is based on the numbers in Table 2 reported by \textcite{LorentzZwick2025Anschriftenstichprobe}.} 
    \label{tab:LorentzTable2}
\end{table}

The table's main message is that the precision target is missed in 76.2\,\% of the SMPs. In the previous census, the target was missed in just under 63\,\% of the municipalities \parencite{StatistischesBundesamtQBZZensus2011}. So the recent census does worse than the previous census, given the reported standard errors. It should be mentioned that in one federal state the precision target was missed in 97.57\,\% of the state's SMPs \parencite{VGgreifswald_2024}.

In general, Table \ref{tab:LorentzTable2} shows better results for larger SMPs. 
According to sampling theory, the standard error should decrease as sample size increases. However, Destatis has not published a table of sample size by municipality size. The observation that the precision target is less often missed in larger municipalities cannot be explained by the published information, since the class intervals in the table do not allow a more in-depth analysis of larger and smaller municipalities. The causes and implications of these precision failures have not been discussed in public.

\subsection{Handling small municipalities}\label{sec:pool}

Estimating the population size for small municipalities with the precision required by the Census Act is difficult when the sample size must remain small. About 52\% of all municipalities have fewer than 2\,000 people. About 200 municipalities have less than 100 inhabitants. Destatis decided for a total enumeration of just 33 communities.

In some states, small municipalities were pooled, where due to the federal organisation of official statistics, some states pooled differently from others. Three states implemented an option where small communities within an administrative unit were pooled into one SMP. Two other states pooled communities with 2\,000 people or fewer within an administrative unit, while larger communities within the unit formed SMPs on their own \parencite{Bretschi2024}.

\textcite {PetersLorentz2025} first described how the population of these pooled SMPs is computed (about 18 months after the census results were presented to the public). Although the algorithm is still unpublished, the authors made clear that the goal of the estimation was not the best estimate for a municipality, but plausible estimates for the SMP. Therefore, a serious consequence for small municipalities is that the estimation method does not focus on actual population figures, but instead ensures that estimates within an SMP are plausible at the SMP level. The estimation method therefore accepts disadvantages for small municipalities within an SMP to ensure the results do not appear unreasonable at the SMP level. Consequently, Destatis does not give a confidence interval for a community within an SMP, but for the SMP. Note that Table \ref{tab:LorentzTable2} does not allow a more in-depth analysis of the special treatment given to pooled smaller communities. Further details on the performance of the SMP estimates have not been published.

\section{Case Study}\label{sec:Hanau}

To investigate the effect of stratification on the error variance of the regression estimator, we conducted a simulation study based on an anonymised resident registry of the city of Hanau as of October 31, 2025. 

The data was partitioned into 16 strata with their corresponding number of addresses, in accordance with the stratification table. We simulated the additional stratum of addresses without registrations using a random sample of the same size as Destatis documented after the census for this stratum. As a result, the distribution of addresses across these 17 strata, as well as the distribution of residents, is close to the distribution in the 2022 Census.

\subsection{Decrease in variance due to stratification of the residual variance estimator}

To simulate the sample, the same number of enumerated addresses per stratum as given in the stratification table was drawn. The average number of registrations $\lambda_h$ per stratum $h$ was estimated by the quotient of the number of people in the register and verified in the enumeration and the number of addresses. These  $\lambda_h$ were used as the parameter  of a Poisson ($\lambda_h$) distribution.%

The independent variables of the regression are given by the po\-pu\-lation figures from the population register for each address $k$ for the eleven auxiliary variables (cf. Section \ref{sec:Projection}): $x_k = (x_{k,1}, x_{k,2}, \ldots, x_{k,11})$. The dependent variable  $y_k$ for the $k$ addresses of the census sample are simulated by the Poisson distribution mentioned above using $\lambda_h$ as parameter.

We begin by calculating the variance estimator $\hat{V}(\hat{t})$ without using the stratification: 
\begin{equation}
\hat{V}(\hat{t}) = N^2 \cdot \frac{1 - \frac{n}{N}}{n} \cdot \frac{1}{n-1} \sum_{k \in s}(v_{k}-\bar{v})^2 \,.  
\label{eq:V-ohne-Schichtung}
\end{equation}
Furthermore, we estimate $\hat{V}_{H}(\hat{t})$ taking the stratification into account:
\begin{equation}
 \hat{V}_{H}(\hat{t})  = \sum_{h=1}^{H} N_{h}^2 \cdot \frac{1 - \frac{n_{h}}{N_{h}}}{n_{h}} \cdot \frac{1}{n_{h}-1} \sum_{k \in s_{d,h}}(v_{k}-\bar{v}_{d,h})^2 \,.
\label{eq:V-mit-Schichtung} 
\end{equation}

A direct determination of the relative standard errors according to formula \ref{eq:tatsRSE} is not intended here. We are solely interested in the ratio of $rse(\hat{t})$ and $rse_{H}(\hat{t})$ in order to measure the effect of inappropriate stratification. In the simulation, the quotient results in
\begin{equation}
\frac{rse(\hat{t})}{rse_{H}(\hat{t})} = \sqrt{\frac{\hat{V}(\hat{t})}{\hat{V}_{H}(\hat{t})}} \approx \sqrt{6.36} \approx 2.52 \,. 
\end{equation}
Consequently, omitting stratification increases the error variance by more than a factor of 6, and the relative standard error by about a factor of 2.5. Since formula \ref{eq:V-mit-Schichtung} was used instead of formula \ref{eq:V-ohne-Schichtung} for calculating the standard errors reported to the municipalities, the standard error reported there is too small, the actual confidence intervals are wider, and the extent to which the precision targets were missed is significantly greater than claimed (see Section \ref{sec:MissingPrecision}.) 

\subsection{Multicollinearity and Leverage}
\label{sec:Multikoll} 

As mentioned in Section \ref{sec:Projection}, the regression model used eleven auxiliary variables: the total number of persons registered at each address, the number of registered males, the number of registered German citizens, and the number of registered persons in each of eight age categories. Within an SMP, the regression model may not be estimable because of (approximate) multicollinearity, which can cause the design matrix to become singular. In such cases, Destatis first reduced the number of age categories in the regression from eight to five. If the design matrix remained singular, the number of age categories was reduced to three. If singularity persisted, ratio estimation was used.\footnote{This procedure is described in an internal Destatis document, which was obtained through a freedom of information request.} Thus, multicollinearity may necessitate the use of different estimation models across SMPs.

A common diagnostic for multicollinearity is the variance inflation factor (VIF). In the case study reported here, we observe VIF values up to 46.67. The mean VIF across all eleven predictors is 9.02. Although multicollinearity does not necessarily affect the estimated population totals, it can amplify the influence of observations with a high leverage effect. In particular, observations with unusual combinations of predictor values can exert a disproportionately large influence on the fitted regression function and potentially alter the resulting predictions, even if the residual variance remains approximately unchanged. Predictions for observations that lie far from the centre of the predictor space are therefore particularly prone to error \parencite[261]{SeberLee2003}.

\begin{figure}[tbp]
    \centering
    \includegraphics[scale=1.1]{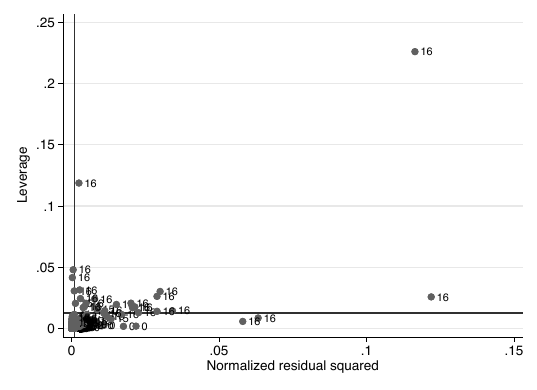}
    \caption{Regression diagnostics for the projection model using a sample from the Hanau population register. The numbers in the plot represent the stratum IDs of the observations}
    \label{fig:HanauLeverage}
 \end{figure} 
 
In the presence of highly correlated predictors, even a single observation, or a small number of observations, can substantially alter the fitted regression function. The resulting coefficient estimates may be unstable.\footnote{For example, \textcite[344]{KnobelspiesMunnich2008} point out that more extensive models may produce implausible estimates in individual cases. Extreme outliers in the estimation distributions may prompt the selection of a more suitable regression model.}

Figure \ref{fig:HanauLeverage} illustrates that the observations associated with the largest residuals and, in particular, those exerting the greatest influence on the estimation (leverage) all originate from the upper stratum, ID 16. This suggests that large buildings with unusual covariate patterns may disproportionately influence the resulting estimates. As discussed in the next section, large buildings also appear to be associated with additional nonsampling errors. However, regression diagnostics are not mentioned in any census document.

\section{Nonsampling errors}
\label{sec:Nonsampling}

Since nonsampling errors constitute major components of the total error in register-based estimates \parencite{Biemer2010a, BiemerAmaya2021}, they can have a substantial impact on the accuracy of census results. The recent UNECE Recommendations for the 2030 Round of Population and Housing Censuses emphasis that conventional measures of sampling error do not account for nonsampling errors, which are particularly relevant in censuses given their objective of covering the entire population \parencite[para. 551]{UNECE2025}. Accordingly, a comprehensive assessment of census quality requires the identification, measurement, and evaluation of nonsampling errors.

However, the quality report on the 2022 Census \parencite{DestatisZensus2022QB2024} does not include a dedicated section on nonsampling errors. The section addressing sampling errors notes that no other potential sources of error, apart from sampling errors, were quantified in the 2022 Census. In the following, we examine as examples three potential sources of nonsampling error that may have been relevant to the 2022 Census.

\subsection{Verification of Residence}
\noindent During the Census, interviewers were sent to a sample of addresses from a register to enumerate everyone at each address. For each person, at least last name, first name, sex, and date of birth had to be recorded. Proxy responses have been permitted. If this set of core characteristics were collected completely, the person corresponding to this record was considered verified at this address. Since the definition of the population (see Section \ref{sec:Population}) refers to the place where a person should have registered according to law, the record had to be compared to the registered people at this address and other potential places of residence (see Section \ref{sec:RecordLinkage}).   

This approach creates different sources of nonsampling error. For example, since no personal contact was required, the enumeration within an address or flat might be incomplete. For example, foreigners with limited language skills or unclear legal residency status might prefer not to be enumerated. 

If the enumeration of an address could not be completed, the address was classified as incomplete. Destatis has not publicly documented how such addresses are handled in the estimation process. Following objections to the census results raised by hundreds of municipalities, the authority clarified its approach in correspondence with their legal representatives. Residents associated with incomplete addresses were checked for multiple residences. If no other residence at which the person was legally required to register was identified, the register data were used.

However, the interviewer could also fail to establish contact. The contact procedure consisted of the following steps: a written notification of the intended visit, followed by a personal visit. If no contact was established, a second written notification was sent, followed by a second personal visit. If contact still could not be established, a questionnaire was sent by post. If no response was received following these attempts, it was assumed that the person required to provide the information no longer resided at the address in question. Ultimately, the person was treated as not residing at that address on the census reference date.

If a person could not be contacted at a particular address, the question arises whether only that person was considered not to reside there, or the entire address was classified as incompletely enumerated. Under the first approach, the person would have been excluded from the population count; under the second, the person (or all people residing at the address) would have been imputed from the register data. Moreover, a third category was used: nonresponse. Given the two procedures described above, it is unclear under what circumstances a person (or an address) would have been classified as a nonresponse case. Finally, if imputed data is used for an address, the procedure for how this address was used within the estimation framework is not described anywhere. No data on nonresponse, imputation or incomplete address information has been published by official statistics. However, an independent survey reported by \textcite{Gehr2024} across all communities in one federal state shows that not all sites completed the surveys. In large municipalities, more than 5\,\% of communities reported completing only up to 85\,\% of the residence verifications. 

\subsection{Record-Linkage in the Census}\label{sec:RecordLinkage}

The census used record-linkage of people in the check for multiple registrations \parencite{Wittmaack2025} and the cross-component plausibility checks \parencite{Bretnuetz2024}.

Since Germany currently has no national identification number, record linkage is based on quasi-identifiers (QIDs, \cite{Christen2012}) such as names, date of birth, place of birth, and sex. Record-linkage on QIDs suffers from data errors and insufficient entropy, so that different people with similar sets of QIDs can not be separated without errors \parencite{ChristenSchnell2023}. Except for the publication by \textcite{Wittmaack2025}, Destatis has not published anything concerning record linkage in the census: no source code, no linkage statistics such as estimates of precision and recall in a validation sample, nor an analysis of potential linkage bias \parencite{Bohensky2016}.

\subsection{Interviewer clustering effect on sampling variance}
\label{sec:InterviewerEffects}

In survey methodology, the effect of interviewers on survey results is well documented \parencite{WestBlom2017}. Therefore, it is reasonable to assume that the extent of incomplete enumerations might depend on interviewer characteristics, such as motivation or workload. Statistically, these nonsampling errors introduce dependencies between observations, since the enumerations within an address are done by the same interviewer \parencite{ElliottWest2015}. These interviewer effects introduce additional clustering of respondents within addresses that is not accounted for by residential homogeneity or in the variance estimation \parencite{SchnellKreuter2005}. Therefore, variance estimations will underestimate sampling variance. This effect has not been considered in the sample design.

It should be kept in mind that the census consists of a series of surveys. The initial full sample of owners, property managers and other responsible parties required well over 23 million persons and entities to provide information on housing. For the main sample, about 6\,000 temporary survey offices in the municipalities for about 6\,499 SMPs were established. In total, about 100\,000 enumerators should have contacted the respondents in the household sample. In addition, the total enumeration of institutions required information from about 60\,000 institutional managers providing the enumeration of people living in group quarters. Given the federal organisation of statistics, this workload and the coordination effort required are substantial. The majority of people involved in organising and conducting fieldwork are civil servants and administrative clerks, trained for the fieldwork once in their lifetime for 4--8 hours. Such a setting will induce variance between interviewers and survey offices that is not accounted for in variance estimation.

\subsection{Neglect of nonsampling errors in the design of the census}\label{sec:NonsamplingDesign}

Nonsampling errors should have been explicitly considered in the design of the census sample, and they were not. For instance, a more realistic simulation of fieldwork challenges and the characteristics of hard-to-count areas could have informed sample allocation. Rather than concentrating resources in areas that were easy to enumerate, higher sampling fractions and greater enumerator effort should arguably have been allocated to areas known for enumeration problems, such as large buildings and non-residential structures (for example, ships, campsites and temporary accommodations for refugees).  

Furthermore, the procedures for addressing sample nonresponse were not applied consistently across municipalities. In some municipalities, the mandatory response requirement was apparently not enforced. Such inconsistencies may have increased both the variance of the estimates and the risk of nonresponse bias. Moreover, the weighting adjustment for sample nonresponse did not explicitly address the potential for nonresponse bias, but instead assumed a missing completely at random (MCAR) mechanism. A nonresponse adjustment informed by findings from previous studies of nonsampling errors could therefore have produced different estimates.

The failure to account for nonsampling errors in the census should thus be seen not as a shortcoming in documentation (see Section \ref{sec:docu}), but as a substantive weakness in the design of the census.

\subsection{Absence of evidence is not evidence of absence}
Destatis has conducted no studies on nonsampling errors in the census context. No paradata or interim results are available at the SMP level. Access to enumeration results at the address level is unavailable. These restrictions make independent research on nonsampling errors in the Census impossible. Destatis effectively prevents such research while simultaneously criticising municipalities for lacking concrete evidence of errors. This creates a statistical Catch-22 for the municipalities. Destatis may have required census offices to document their errors themselves, but this would have created a conflict of interest, as the census offices would potentially expose themselves to accountability.

From a methodological perspective, independent research during the fieldwork would have been optimal. Destatis argued that quantification of non\-samp\-ling-errors would have no impact on the resulting population counts (we consider this argument as misleading, see Section \ref{sec:docu}). Due to this policy, studies on non-sampling errors do not exist for the census. Therefore, providing here a detailed list of potential error sources \parencite{Weisberg2005a, BiemerAmaya2021} would be of limited value.

The article by \textcite{Altman1995} is frequently cited to illustrate the methodological principle that an empirical claim requires the demonstration that no known artefact can generate the observed result. In science, therefore, the burden of proof is with the party making the claim. Destatis reverses the burden of proof: A municipality whose continuous population statistics disagree with census results must prove that the census results are wrong.

\section{Quality control by a follow-up survey at the addresses sampled during the Census}

The EU regulatory framework for the 2021 census round did not require a post-enumeration survey (PES) specifically. It did, however, require Member States to assess and report on census quality. For the 2021 round, Commission Implementing Regulation (EU) 2017/881 requires reporting on \enquote{coverage assessment activities} and, specifically, on the \enquote{method of assessing under- and over-coverage, including information on the quality of the under- and over-coverage estimates} (Annex, §3.3.2). A PES is mentioned only \enquote{where applicable}; thus, the regulation mandated coverage assessment and reporting, but left the choice of methodology to the Member States \parencite[Annex, §3.3.2]{EuropeanCommission2017}.

\begin{table}
\centering
\caption{The published results of the Follow-Up Survey to the 2022 Census}
\label{tab:coverage-germany}
\begin{tabular}{lrrr}
\toprule
Age/Sex & Total & Female & Male \\
\midrule
\multicolumn{4}{l}{\textit{Under-coverage (estimated)}} \\
Total             & 1,274,121 & 623,094 & 651,027 \\
Under 15 years    &   210,514 & 111,348 &  99,166 \\
15 to 29 years    &   340,788 & 159,941 & 180,847 \\
30 to 49 years    &   327,153 & 143,577 & 183,576 \\
50 to 64 years    &   233,877 & 112,669 & 121,208 \\
65 to 84 years    &   140,804 &  81,143 &  59,661 \\
85 years and over &    20,985 &  14,416 &   6,569 \\
\midrule
\multicolumn{4}{l}{\textit{Over-coverage (estimated)}} \\
Total             & 3,585,352 & 1,786,796 & 1,798,556 \\
Under 15 years    &   561,239 &   283,981 &   277,258 \\
15 to 29 years    &   558,845 &   252,929 &   305,916 \\
30 to 49 years    & 1,006,611 &   489,379 &   517,232 \\
50 to 64 years    &   839,979 &   411,123 &   428,856 \\
65 to 84 years    &   516,203 &   283,243 &   232,960 \\
85 years and over &   102,475 &    66,141 &    36,334 \\
\bottomrule
\end{tabular}
\end{table}
For quality control, the German 2022 Census Act explicitly required a follow-up survey at the same sampled addresses after the census survey. This follow-up survey (FU in the following) is therefore not a Post-Enumeration Survey, since addresses missed by the census sampling frame will also be missed by the FU. The design required by law impedes the independent estimation of undercount. The article describing the FU in the previous census \parencite[214]{KlinkBihler2015Asta} recommended reconsidering whether to use a subsample or an independent sample. The official legal assessment of the 2021 Census \parencite{Hannappel2016} also recommends reconceptualising the FU. Despite this, the 2022 Census FU replicates the 2011 Census FU.

There is no published documentation of the results of the FU ($n \approx 400{,}000$). The census quality report does not contain any results from the FU, nor is there any other publication reporting its findings.

In response to repeated enquiries, Destatis stated that the results are available on the Eurostat Census Hub webpage.\footnote{\url{https://ec.europa.eu/CensusHub/selectHyperCubeDataSets?qhc=true\&clearSession=true\&language=en} (Domain: Census 2021 QHC; select the variable COV\_IND and then the categories \enquote{under-coverage} and \enquote{over-coverage}).} At the time of the enquiry, however, the webpage was inaccessible. It took Eurostat ten days to grant access. At the time of writing this paper, the data had once again been inaccessible for ten days. Following a third enquiry, Destatis provided Table \ref{tab:coverage-germany} without any further explanation. 
Without additional information, Table \ref{tab:coverage-germany} may satisfy legal requirements but is not suitable for assessing census quality.

\section{Lack of documentation}
\label{sec:docu}

The UN-DESA handbook \parencite[334]{UNDESA2021} recommends that every country prepare a comprehensive methodological census report. Such a report should cover all stages and aspects of census planning and implementation, including field operations, data processing, analysis, dissemination, and evaluation. In contrast, the quality report on the 2022 Census \parencite{DestatisZensus2022QB2024} spans 15 pages. It provides no details on fieldwork  or data processing. Furthermore, it provides no direct references to the equations used in the estimation. 

Six months after the official population figures were released, Destatis published the first technical documentation on the projection methodology \parencite{LorentzZwick2025Anschriftenstichprobe}. Further eight months later, the modification regarding the estimation procedure for small communities was mentioned  \parencite{PetersLorentz2025}. Based on these publications, neither the estimation procedure nor the associated standard error calculation could be mathematically verified. Attempts to clarify these ambiguities through a series of inquiries and a formal request for the source code were denied by Destatis. The internal document outlining the estimation method (without source code) was obtained four months later through a Freedom of Information Act request.

Notably, the Census Act for the previous census included a specific provision (§17 (5)) requiring a technical report detailing the assumptions underlying the sampling design, the extent to which these were validated by the sample survey results, and how the results informed adjustments to the estimation procedure. Additionally, detailed reports on the FU were to be submitted by each federal state. Although the Census Act 2022 closely mirrored the structure of the 2011 Act, these specific requirements were omitted. 

To summarise this section, the documentation appears incomplete by scientific standards. However, in their responses to objections against the census, two federal statistical offices \parencite{HSL2025, SAMV2026} note that neither the estimation of the standard error nor the quantification of non-sampling errors would have affected the estimated population number. This is literally correct only after the census (see Section \ref{sec:NonsamplingDesign}). From a scientific perspective, to ignore uncertainty in estimates is unacceptable. This illustrates the mixture of institutional logics within the German statistical system. If they concur, the institution opts for the legal logic. Therefore, the statistical offices (for example, \cite{HSL2025}) describe the census not as a research project, but as an administrative act. Hence, research criteria such as reproducibility are considered inappropriate. The statistical offices see the conceptual description of an estimation (for example, using a GREG estimator without providing details) as sufficient \parencite{SAMV2026}, while a scientific review would not permit such a global reference. The key question is whether such a policy aligns with the European Code of Practice.

\section{Conclusion}

The main objections to the 2022 Census, in our view, rest on principles that are widely shared among statisticians and survey methodologists.

The German 2011 and 2022 Censuses used a unique population definition in Europe, complicating cross-national comparisons. Methodological documentation is fragmented across roughly 100 publications and lacks sufficient technical detail for independent verification. No source code for any census step has been made publicly available.

The sample design has been stratified according to the number of residents recorded in the register. Alternative allocation criteria have not been considered. 

It is uncommon and mathematically incorrect to compute the total estimator for all units in the sample without stratification while estimating the variance using a stratified approach. Therefore, the standard error is likely underestimated. At any rate, Destatis states that the precision targets were missed in 76.2\% of municipalities. Given that the failure rate in the 2011 Census was approximately 63\% \parencite[7]{StatistischesBundesamtQBZZensus2011}, it is noteworthy that the same methodology has been applied in 2022. \textcite[17]{LorentzZwick2025Anschriftenstichprobe} cite the 2018 Federal Constitutional Court ruling on the 2011 Census to justify using the same estimation method in 2022 as in 2011. It is important to recognize that the court’s decision addressed legal and constitutional issues, not statistical validity.

It should be noted that publications of the 2022 Census tend to focus on the estimated sampling error, while neglecting the likely more important non-sampling errors. The 2022 Census Quality Report explicitly states that non-sampling errors have not been quantified \parencite{DestatisZensus2022QB2024}. Issues such as nonresponse, incomplete enumerations, and data-entry errors are not addressed in any technical publication. This includes the absence of discussions of record-linkage pro\-cedures or the potential for linkage bias.

Finally, the 2022 Census had no PES, but a follow-up survey. By design, the follow-up survey cannot detect buildings not enumerated in the census.  Non-residential structures, where permanent residential use may be legally restricted,  such as flats in commercial buildings, ships, garden sheds and campsites, tend to be missed by registers.  No further results from the follow-up survey beyond the summary table (fully reproduced as Table \ref{tab:coverage-germany}) have been published. 

Our concerns are not about legal issues but about the statistical validity and trustworthiness of the census results. An exclusive focus on the administrative act of establishing official population figures and on formal legal consistency leaves no room for criteria used in scientific research practice. We consider it essential that the technical details of the methods be fully transparent to allow independent verification and perhaps even detailed replication. Treating the underlying computations as a black box is unlikely to strengthen public confidence in official statistics. On the contrary, a lack of transparency may gradually erode such confidence over time \parencite{Spiegelhalter2017, Pullinger2020}.

Given that the next census in 2031 will transition to an entirely different methodology, namely a fully register-based census, substantially more comprehensive and transparent methodological documentation will be required. Nevertheless, the current draft of the 2031 Census Act \parencite{BMI2026RegisterCensus} mentions no quality control or documentation requirements. For this reason, if the final census act does not explicitly mention public access to procedures, program source code, paradata, and intermediate results for an academic census research program independent of Destatis, the next census will not provide the tools needed for an independent methodological assessment of census procedures.

\subsection*{Acknowledgements}

A consortium of 302 municipalities funded the first steps of this study. Grammarly was used to support proofreading and language editing. We thank Rolf Schmidt for his contributions to the initial technical report.

\printbibliography

\end{document}
\typeout{get arXiv to do 4 passes: Label(s) may have changed. Rerun}